\documentclass{arxiv}

\articletype{regular}

\AtBeginDocument{\renewcommand{\doi}[1]{\href{https://doi.org/#1}{\urlstyle{APACsame}\nolinkurl{#1}}}}

\usetikzlibrary{patterns,positioning,fit,backgrounds,arrows.meta}
\usepackage[acronym,nolist]{glossaries}
\glsdisablehyper
\newacronym{LLM}{LLM}{Large Language Model}
\newacronym{VSUM}{VSUM}{Virtual Single Underlying Model}
\newacronym{CAD}{CAD}{Computer-Aided Design}
\newacronym{CPR}{CPR}{Consistency Preservation Rule}
\newacronym{EMF}{EMF}{Eclipse Modeling Framework}
\newacronym{OCL}{OCL}{Object Constraint Language}
\newcommand{\pfun}{\mathrel{\ooalign{\hfil$\mapstochar~\,$\hfil\cr$\rightarrow$\cr}}}
\newcommand{\compacttable}{\footnotesize\renewcommand{\arraystretch}{1.0}\setlength{\tabcolsep}{4pt}}

\title{ConCón -- Concolic Consistency Analysis under Uncertainty}

\author[$\ast$]{Nathan Hagel}
\author[$\ast$]{Bowen Jiang}
\author[$\dagger$]{Johannes Mäkelburg}
\author[$\ast$]{Thomas Weber}
\author[$\ast$]{Weixing Zhang}
\author[$\ast$]{Arne Lange}
\author[$\ast$]{Ralf Reussner}
\author[$\dagger$]{Maribel Acosta}
\author[$\ast$]{Anne Koziolek}
\affil[$\ast$]{Karlsruhe Institute of Technology (KIT), Germany}
\affil[$\dagger$]{Technical University of Munich (TUM), Germany}


\runningtitle{Concolic Analysis of Multi-Model Consistency}
\runningauthor{Hagel \textit{et al.}}

\begin{abstract}
Engineers of cyber-physical systems describe one system with models of several disciplines and design it in the presence of uncertainty, such as a manufacturing tolerance or an open design decision.
They need to know for which assignments of values to the uncertain attributes (i.e., realizations) each consistency constraint between the models holds.
Existing approaches enumerate or sample the realizations or require engineers to restate the relations between the models in an analyzable form.
In environments that propagate changes between the models automatically, however, these relations already exist as executable \glspl{CPR} and as constraints that an evaluator checks.
In this paper, we present ConCón, which executes the unmodified \glspl{CPR} and the evaluator concolically, with the uncertain attributes as symbolic inputs.
Because \glspl{CPR} react only to changes and do not establish the constraints, ConCón applies each realization as a change and also records the branch decisions of the evaluator.
It reports regions of realizations, each with one verdict (holds or fails) per constraint and the condition that delimits the region.
On two brake systems in the Vitruvius framework, the regions reproduced the verdicts of exhaustive enumeration on a grid and of 1791 further concrete executions between the grid points.
Where many realizations share a path, ConCón needed few executions (3 executions and 0.8\,s in a warm JVM for 4141 realizations, which enumeration covered in 373\,s). On the second system, ConCón took longer than the enumeration of the grid, but derived where between the grid points the verdicts change.
\end{abstract}

\acknowledgment{This work was funded by the Deutsche Forschungsgemeinschaft (DFG, German Research Foundation), SFB~1608, project number 501798263, and by the Topic Engineering Secure Systems of the Helmholtz Association (HGF), and it was supported by KASTEL Security Research Labs, Karlsruhe. This research is edited  by our textician, Daniel Shea. We thank Mattias Ulbrich for his input on the formalization and for the definitions of changes and their propagation in Sect.~\ref{sec:background:vitruvius}.}

\begin{document}
\maketitle
\glsresetall
\urlstyle{rm}

\section{Introduction}

Engineers of cyber-physical systems describe one system using multiple models, such as a specification model, a \gls{CAD} model for 3D modeling of the parts, and a simulation model.
These models stem from different engineering disciplines and overlap, so engineers have to keep them consistent.
In a systematic review of 96 studies on such models, maintaining consistency was among the most cited challenges~\cite{torresSystematicLiteratureReview2021}.
Practitioners report this challenge as well, in a study of 13 industrial model-based development settings~\cite{jongelingConsistencyManagementIndustrial2022}. In a survey on the development of cyber-physical systems, most respondents rated inconsistencies as often or always relevant~\cite{gesmannChallengesDevelopmentCyberPhysical2026}.
In addition, cyber-physical systems are designed and operated in the presence of uncertainty~\cite{zhangUnderstandingUncertaintyCyberPhysical2016}. During design, uncertainty stems, for example, from manufacturing tolerances~\cite{guenov2018margin} and from parameters that cannot yet be specified exactly~\cite{graffComputationSolutionSpaces2016}.
An uncertainty in the model of one discipline can then propagate to the models and analyses of the other disciplines~\cite{duEfficientUncertaintyAnalysis2002,amaralDecompositionbasedApproachUncertainty2014}.

In a brake system, for example, the engineers have not yet selected the brake disc, so its diameter in the specification model is uncertain.
The position of the brake caliper in the \gls{CAD} model is also still open.
Whether the brake disc intersects the brake caliper depends on both values.
The two uncertainties thus propagate from different models to one condition, where they interact~\cite{camaraAddressingUncertaintyInteraction2022,camaraUncertaintyInteractionSoftwareIntensive2026}.
If such an intersection surfaces only late in the process, the design has to be corrected in an unplanned iteration, which can put project deadlines at risk~\cite{eckertDesignMarginsHidden2019}.
Thus, engineers need to know for which realizations (i.e., assignments of values) of the uncertainties each such condition holds.
Engineering design already works with such sets of feasible values, for example in set-based concurrent engineering~\cite{sobekToyotasPrinciplesSetBased1999} and in solution-space methods~\cite{graffComputationSolutionSpaces2016}.

To determine such sets, methods in systems engineering and multidisciplinary design sample the analysis models as black-box functions, linearize them with local sensitivities or fit surrogates to them~\cite{amaralDecompositionbasedApproachUncertainty2014,duEfficientUncertaintyAnalysis2002,fazal2025integration,guenov2018margin,graffComputationSolutionSpaces2016}, so they estimate output statistics or feasible regions from a finite number of evaluations.
Other approaches require the relations between the models in an analyzable form, such as affine mappings between sets of admissible states~\cite{makelburgEstimatingInconsistencyResponse2026} or transformation rules lifted to models with uncertainty~\cite{famelisTransformationModelsContaining2013}.
In environments that propagate changes between the models automatically, however, these relations already exist in executable form.
In the view-based environment Vitruvius~\cite{klareEnablingConsistencyViewbased2021}, \glspl{CPR} restore some consistency relations automatically, by propagating a change that an engineer makes in one model to the dependent models.
A constraint evaluator only checks further consistency constraints on the resulting models~\cite{hagelUncertainTreeAnalyzingMultiModel2026}.
Where the \glspl{CPR} are imperative, restating the \glspl{CPR} and the constraints in an analyzable form thus yields a second description of the same relations, which engineers have to keep in step with every change of the \glspl{CPR}.
In previous work~\cite{hagelUncertainTreeAnalyzingMultiModel2026}, we have proposed UncertainTree, whose state-space exploration (Mode~1) executes the \glspl{CPR} and the evaluators as they are, once for every realization.
However, its cost grows with the product of the domain sizes of the uncertain attributes.

Symbolic execution can cover many realizations with one execution, because one condition characterizes all inputs for which a program takes the same branch decisions~\cite{cadarSymbolicExecutionSoftware2013}.
Its concolic variant records such a condition while the program runs on concrete inputs~\cite{godefroidDARTDirectedAutomated2005,cadarSymbolicExecutionSoftware2013}.
\citet{jiangCoCoPathConcolicExploration2026} have applied it to \glspl{CPR} in CoCoPath, whose symbolic inputs (i.e., variables that stand for every value of their domain) are the decisions that a \gls{CPR} awaits from a user.
However, three properties of consistency preservation prevent a direct application to uncertain model attributes.
First, \glspl{CPR} react only to changes, whereas an uncertain attribute is part of a model state that already exists.
Second, the \glspl{CPR} do not establish the constraints.
In the example, the \glspl{CPR} adapt the \gls{CAD} model to every diameter, but only discs below 330\,mm fit the caliper.
Third, the \glspl{CPR} run inside a modeling framework, whose code also branches on the uncertain values (e.g., when it serializes a model).
In our evaluation, an analysis that disregarded the first or the second property reported a wrong verdict for 38\,\% to 55\,\% of the enumerated realizations of two scenarios.
An analysis that also recorded the branch decisions of the framework did not yield a result.
To the best of our knowledge, no approach has executed existing imperative \glspl{CPR} and constraint evaluators symbolically over uncertain model attributes to characterize entire ranges of realizations for which a constraint holds.

In this paper, we present ConCón, a concolic analysis of multi-model consistency under uncertainty.
ConCón executes the unmodified \glspl{CPR} and the consistency constraint evaluator with the uncertain attributes (i.e., the attributes that engineers annotate with an uncertainty) as symbolic inputs.
To address the three properties, it applies each realization as a change to the models, records the branch decisions of the evaluator in addition to those of the \glspl{CPR}, and restricts the recording to the \glspl{CPR} and the evaluator.
Each explored path yields a region of the uncertainty domain (i.e., the set of realizations that take the same branch decisions).
For each region, ConCón reports one verdict (holds or fails) per consistency constraint and the condition that delimits the region, which we call its extent.
For example, for an uncertain diameter $d$ of the brake disc and an uncertain shift $\delta$ of the caliper position, ConCón reports from two executions that the caliper bridge spans the disc for exactly the realizations with $165 + \delta \geq d/2$.
ConCón realizes the symbolic mode (Mode~2) that we have outlined for UncertainTree~\cite{hagelUncertainTreeAnalyzingMultiModel2026} and builds on the toolchain of CoCoPath.

We present three contributions.
\begin{itemize}
  \item First, we define the semantics of symbolic execution for uncertainty-aware consistency preservation (Sect.~\ref{sec:approach}).
  It comprises the propagation of the realization together with the incoming change (i.e., the change that an engineer makes to a model) in one transaction, the observed evaluation of the constraints, the scope of the recorded branch decisions, and decision variables for uncertain structure (i.e., whether an element exists and which alternative is chosen).
  We state the assumptions under which the resulting regions are correct.
  \item Second, we represent the result as regions that cover the uncertainty domain when the exploration is complete, each with its verdicts, extent, affected model elements (i.e., the attributes whose values carry a symbolic expression over the uncertain attributes) and, where the extent permits, probability (Sect.~\ref{sec:results}).
  \item Third, we implement ConCón for Vitruvius and the \gls{OCL} evaluator VitruviusOCL, based on the dynamic taint tracker Galette~\cite{houghDynamicTaintTracking2025}, the concolic library Knarr and the SMT solver Z3 (Sect.~\ref{sec:implementation}).
  ConCón analyzes the \glspl{CPR} and the evaluator without changes to their code, although library methods that compute on the representation of a value need a symbolic model in the taint tracker.
\end{itemize}

We evaluated ConCón on two brake systems, the one of the UncertainTree pre-study~\cite{hagelUncertainTreeAnalyzingMultiModel2026} and one that connects five models through \glspl{CPR} developed independently of ConCón.
On both systems, the regions gave the same verdict per constraint as Mode~1 for every enumerated realization.
For the largest domain of the first system, ConCón needed 3 concrete executions and 0.8\,s in a warm JVM (i.e., with the classes already instrumented), where Mode~1 enumerated 4141 realizations in 373\,s.
On the second system, ConCón was slower than Mode~1, because every transaction propagates through five models in the instrumented JVM and each path covered only 4 to 15 realizations of the grid on average.

\section{Background and Running Example}

\begin{figure*}[t]
  \centering
  \includegraphics[width=\textwidth]{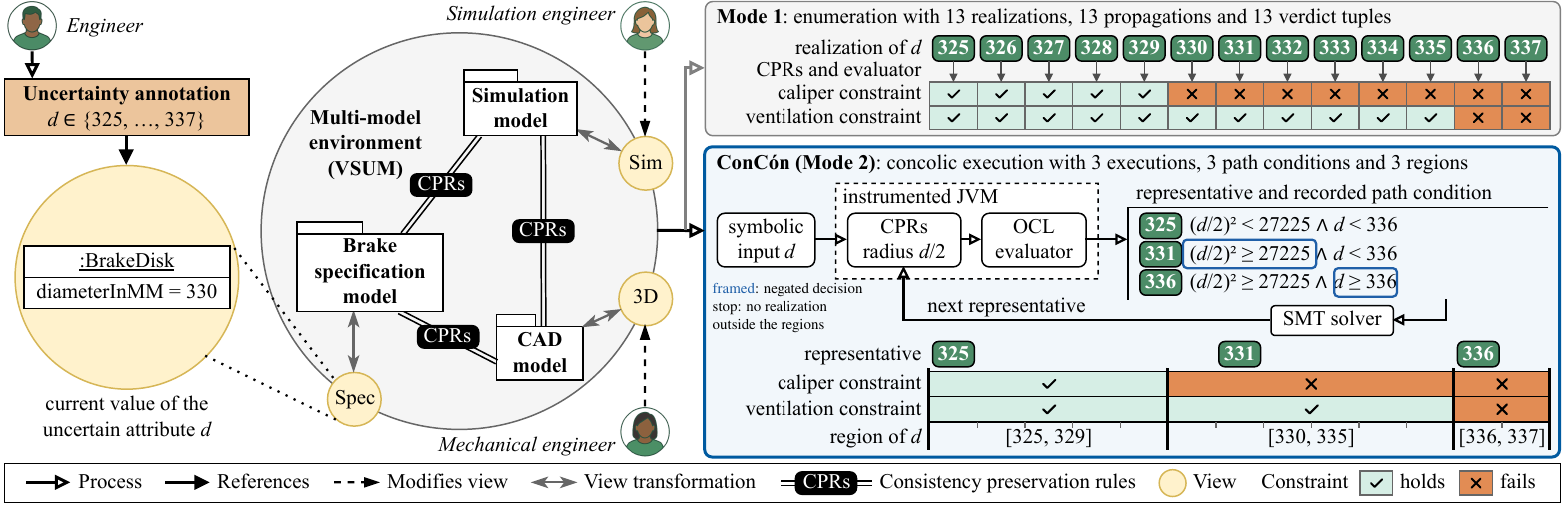}
  \caption{Setting and analysis modes of UncertainTree for the running example. Engineers attach an uncertainty annotation to the diameter $d$ of the brake disc in a \acrshort{VSUM} whose models are kept consistent by \acrshortpl{CPR} (left, adapted from \citealt{hagelUncertainTreeAnalyzingMultiModel2026}). Mode~1 propagates each of the 13 realizations and evaluates the constraints on every resulting state. ConCón (Mode~2) treats $d$ as a symbolic input and executes the \acrshortpl{CPR} and the evaluator once per path. The three recorded path conditions partition the uncertainty domain into three regions with one verdict per constraint. ConCón starts with the realization 325. The solver derives 331 by negating the caliper decision of the first path and 336 by negating the ventilation decision of the second path (framed). After the third execution, no realization lies outside the three regions.}
  \label{fig:overview}
\end{figure*}

We illustrate each concept of this section with the brake system of the UncertainTree pre-study~\cite{hagelUncertainTreeAnalyzingMultiModel2026}, based on~\cite{hagelExplainabilityAutomatedCrossDomain2025}, which serves as our running example.

\subsection{Consistency Preservation in Vitruvius}
\label{sec:background:vitruvius}

Vitruvius combines the models of a system into a \gls{VSUM} and keeps them consistent with \glspl{CPR}~\cite{klareEnablingConsistencyViewbased2021}.
Following \citet{jiangCoCoPathConcolicExploration2026}, we identify the $i$-th metamodel of a \gls{VSUM} with the set $M_i$ of its models and view the models of the \gls{VSUM} as a tuple $m = (m_1, \dots, m_n) \in M = M_1 \times \dots \times M_n$.
We call such a tuple a \emph{state} of the \gls{VSUM}.
We write $\mathit{Ch}$ for the set of changes, i.e., of finite sequences of edits, and $\gamma, \gamma' \in \mathit{Ch}$ for changes.
Their concatenation $\gamma \mathop{;} \gamma' \in \mathit{Ch}$ is the change that applies the edits of $\gamma$ before those of $\gamma'$.
Developers write \glspl{CPR} in the Reactions language, which is compiled to Java code.
When a developer changes a model, Vitruvius records the change and propagates it.
Each \gls{CPR} that reacts to an edit of the change updates the dependent models. These updates may trigger further \glspl{CPR}.
The partial function $\mathit{prop} : M \times \mathit{Ch} \pfun M$ applies the edits of a change in order in one transaction and runs the \glspl{CPR} that they trigger until no \gls{CPR} is triggered any more.
It is defined if the edits are applicable and the propagation terminates with a unique result.
In the running example (Fig.~\ref{fig:overview}, left), the \gls{VSUM} contains a brake specification model and a \gls{CAD} model of the brake disc and the caliper.
We write $d$ for the diameter of the brake disc in the brake specification model.
The \gls{CPR} \texttt{updateDiameter} reacts to a change of $d$.
It sets the \gls{CAD} parameter \texttt{Diameter} to $d$ and the radius of the brake-disc cylinder in the \gls{CAD} model to $d/2$.

Consistency constraints, written as \gls{OCL} invariants, then check the models that result from change propagation.
In this paper, we evaluate them with VitruviusOCL~\cite{oesterleVitruviusOCLDeclarativeLanguage2026}, which extends OCL with, among others, navigation between corresponding elements of different models of a \gls{VSUM}.
We write the constraints as predicates $\kappa_1, \dots, \kappa_r : M \to \{\top, \bot\}$, where $\top$ means that the constraint holds and $\bot$ that it fails.
They declare the consistency relation $\mathit{CR}_\kappa = \{ m \in M \mid \kappa_j(m) = \top \text{ for all } j \in \{1, \dots, r\} \}$.
The running example has three constraints.
The \emph{caliper constraint} requires that the brake-disc cylinder does not intersect a cuboid of another component, such as the caliper.
For the geometry of the example, it holds if and only if $(d/2)^2 < 27225 = 165^2$ (i.e., for $d < 330$).
The \emph{ventilation constraint} requires that a brake disc with $d \geq 336$ is not ventilated.
Because the disc of the example is ventilated, this constraint fails for $d \geq 336$.
The \emph{cuboid constraint} requires that cuboids of different components do not intersect. It does not read $d$.

The Reactions language is imperative.
\glspl{CPR} written in it imply the consistency relation that they preserve~\cite[Sect.~4.1.4]{klareBuildingTransformationNetworks2021}, which we write as $\mathit{CR}_{\mathrm{CPR}} \subseteq M$.
It consists of the states that the \glspl{CPR} leave unchanged. If one application of the \glspl{CPR} yields such a state, these are the states that the \glspl{CPR} produce.
We call a state \emph{consistent with the \glspl{CPR}} if it lies in $\mathit{CR}_{\mathrm{CPR}}$ and \emph{consistent} if it lies in both $\mathit{CR}_{\mathrm{CPR}}$ and $\mathit{CR}_\kappa$.
The \glspl{CPR} do not need to preserve $\mathit{CR}_\kappa$~\cite[Sect.~3.1.3]{klareBuildingTransformationNetworks2021}, so $\mathit{prop}(m, \gamma)$ can lie outside $\mathit{CR}_\kappa$ for a state $m \in \mathit{CR}_\kappa$.
In the terms of triple graph grammars, \glspl{CPR} with $\mathit{CR}_{\mathrm{CPR}} \subseteq \mathit{CR}_\kappa$ are domain correct~\cite[Sect.~3.4]{anjorin_20_2016}.
For example, with $d = 330$ and the radius 165, the models are consistent with the \glspl{CPR} and violate the caliper constraint.
Thus, an analysis of consistency under uncertainty must evaluate the constraints after propagation.

\subsection{Uncertainty Annotations and Mode~1}

UncertainTree lets engineers attach uncertainty annotations to model elements~\cite{hagelUncertainTreeAnalyzingMultiModel2026}.
An annotation is an instance of the uncertainty metamodel of UncertainTree, which builds on the metamodel of UnCertaGator~\cite{hagelUnCertaGatorPropagationUncertainty2026} and on the conceptual model of uncertainty representations by~\citet{makelburgSurveyingUncertaintyRepresentation2026}.
ConCón uses only the domain and the location of an annotation.
An annotation references an attribute of one or more model elements and gives the domain of the values that this attribute may take.
A domain is a discrete or continuous range, fixed or relative to the current value, a choice among alternatives, or the existence of an element.
We call an attribute that is referenced by an annotation an \emph{uncertain attribute} and its value in the model its \emph{current value} (called the nominal value in~\citet{hagelUncertainTreeAnalyzingMultiModel2026}).
The \emph{given state} is the state of the \gls{VSUM} before any realization of the uncertainty.
For $k$ annotations with the domains $D_1, \dots, D_k$, a \emph{realization} $x = (x_1, \dots, x_k)$ assigns to each annotation one value $x_i \in D_i$.
The \emph{uncertainty domain} $D = D_1 \times \dots \times D_k$ is the set of all realizations.
In the running example, the diameter $d$ of the brake disc is not yet decided.
Its annotation gives a discrete range from 5 below to 7 above the current value of 330\,mm, so $d$ ranges over the integers from 325 to 337.

Mode~1 of UncertainTree (Fig.~\ref{fig:overview}, top right) enumerates the realizations, materializes each of them through the \glspl{CPR}, and evaluates every constraint on the resulting state (i.e., the models after the propagation of one realization)~\cite{hagelUncertainTreeAnalyzingMultiModel2026}.
\citet{hagelUncertainTreeAnalyzingMultiModel2026} name the discretization of continuous dimensions at varying granularity as one way to reduce the cost of Mode~1.
The implementation of Mode~1 enumerates a continuous domain on a grid whose step size the annotation gives.
For the annotation of $d$, Mode~1 evaluates 13 realizations.
However, the number of realizations grows with the product of the domain sizes of all uncertain attributes, resulting in a combinatorial explosion.

\subsection{Concolic Execution, Dynamic Taint Tracking and CoCoPath}

Concolic execution runs a program on concrete inputs and records, for every branch that depends on an input, the condition that the input satisfies~\cite{godefroidDARTDirectedAutomated2005,cadarSymbolicExecutionSoftware2013}.
The conjunction of these conditions is the \emph{path condition} of the run.
Negating one condition and passing the result to an SMT solver such as Z3~\cite{demouraZ3EfficientSMT2008} yields an input for another path.
For example, a run with $d = 325$ through a branch on $d \geq 336$ records $d < 336$.
The negated condition $d \geq 336$ yields the input 336 or 337 for the other branch.

Dynamic taint tracking attaches a tag to a value and propagates the tag at run time to every value that the program computes from it.
Galette implements dynamic taint tracking for current JVMs by instrumenting the bytecode of the application and of the Java class library~\cite{houghDynamicTaintTracking2025}. We call a JVM with these instrumented classes an \emph{instrumented JVM}.
Knarr, a component of the concolic fuzzer CONFETTI, uses symbolic expressions as taint tags and adds the condition of every branch on tagged data to the path condition~\cite{kukuckaCONFETTIAmplifyingConcolic2022}.
\citet{jiangCoCoPathConcolicExploration2026} have combined Galette and Knarr with Z3 in CoCoPath to explore the paths of \glspl{CPR} in Vitruvius.
CoCoPath treats the inputs that a \gls{CPR} awaits from a user as symbolic inputs, adds a condition to the path condition at each decision point on such an input, and derives one target model per path~\cite{jiangCoCoPathConcolicExploration2026}.
The approach provides two mechanisms for recording these conditions.
The first mechanism intercepts conditional branch instructions whose operands carry a tag and derives the conditions from them, so the \glspl{CPR} remain unchanged.
In the second mechanism, the code of a \gls{CPR} calls a helper at each decision point to add the condition to the path condition.
This mechanism does not capture decisions in third-party libraries~\cite{jiangCoCoPathConcolicExploration2026}.
\citet{jiangCoCoPathConcolicExploration2026} implemented the second mechanism for Vitruvius.
They implemented the first mechanism only for plain Java model transformations, in a separate prototype.
ConCón implements the first mechanism for Vitruvius, with the branch recording that Galette provides in its integration with Knarr.
ConCón thereby also records the branch decisions of the OCL evaluator VitruviusOCL~\cite{oesterleVitruviusOCLDeclarativeLanguage2026}.
Table~\ref{tab:predecessors} compares ConCón with Mode~1 and with CoCoPath.

\begin{table}[t]
  \centering
  \caption{Mode~1 of UncertainTree, CoCoPath and ConCón.}
  \label{tab:predecessors}
  \compacttable
  \begin{tabularx}{\columnwidth}{@{}l*{3}{>{\raggedright\arraybackslash}X}@{}}
    \toprule
    & Mode~1 & CoCoPath & ConCón \\
    \midrule
    Inputs & uncertain attributes, enumerated & user inputs awaited by a \gls{CPR}, symbolic & uncertain attributes, symbolic \\
    Recorded branches & none & \glspl{CPR} & \glspl{CPR} and evaluator \\
    Constraints & evaluated per realization & specified manually, restrict the inputs & evaluated, branches recorded \\
    Result & verdicts per realization & one target model per path & regions with verdicts and extent \\
    \bottomrule
  \end{tabularx}
\end{table}

\section{Symbolic Execution of Consistency Preservation}
\label{sec:approach}

\subsection{Overview}
\label{sec:approach:overview}

ConCón executes the \glspl{CPR} and the consistency constraint evaluator concolically, with the uncertain attributes as symbolic inputs (Fig.~\ref{fig:overview}, bottom right).
Let $m^0$ be the given state, $\Delta \in \mathit{Ch}$ an incoming change, which may be empty, and $D$ the uncertainty domain of all annotations.
For a realization $x \in D$, the change $\mathit{set}_x$ sets the attributes of every annotation $i$ to the values that $x_i$ determines.
For an existence or choice annotation, $\mathit{set}_x$ deletes the element if $x$ marks it as absent and selects the alternative that $x$ chooses.
The \emph{realized state} is $s(x) = \mathit{prop}(m^0, \mathit{set}_x \mathop{;} \Delta)$.
We assume that this propagation is defined for every $x \in D$.
We also assume that $m^0$ is consistent with the \glspl{CPR}. Because the \glspl{CPR} preserve $\mathit{CR}_{\mathrm{CPR}}$, every realized state is then consistent with the \glspl{CPR} as well, so it is consistent if and only if all constraints hold in it.
The \emph{verdict vector} $v(x) = (\kappa_1(s(x)), \dots, \kappa_r(s(x)))$ holds one verdict per constraint.
The annotations do not define an order among the edits of $\mathit{set}_x$.
We therefore assume that $s(x)$ does not depend on the order in which these edits are applied (\emph{order independence}). The edits of $\Delta$ keep their order.

An execution of ConCón with $x$ records the branch decisions of the \glspl{CPR} and of the evaluator that depend on a symbolic input.
Their conjunction is the \emph{path condition} $\mathit{pc}(x)$, a formula over one symbolic input per annotation.
A realization $y$ satisfies $\mathit{pc}(x)$ if $\mathit{pc}(x)$ holds when the symbolic input of each annotation $i$ takes the value $y_i$.
In the running example, $d$ denotes the attribute, its symbolic input and its value.
The \emph{region} of $x$ is $R(x) = \{ y \in D \mid y \text{ satisfies } \mathit{pc}(x) \}$.
We call $x$ the \emph{representative} of this region.
ConCón reports $v(x)$ for the whole region.
In Fig.~\ref{fig:overview}, the representatives 325, 331 and 336 yield the regions from 325 to 329, from 330 to 335 and from 336 to 337.

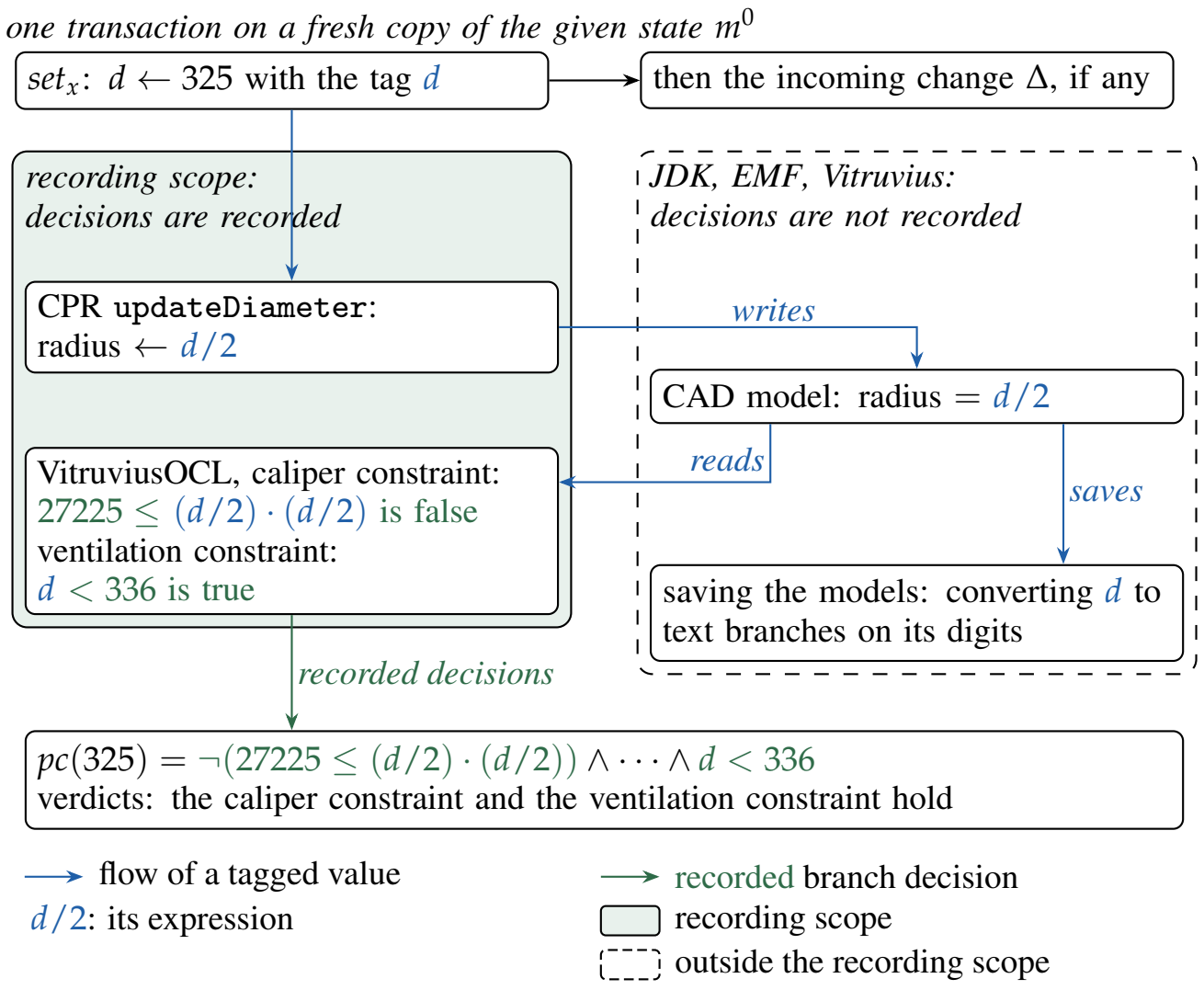
\begin{figure}[t]
  \centering
  \begin{tikzpicture}[
    font=\scriptsize,
    >={Stealth[length=3.5pt]},
    box/.style={draw, rounded corners=2pt, fill=white, inner sep=2.5pt, align=left, text width=104pt},
    lanelabel/.style={font=\scriptsize\itshape, anchor=north west, inner sep=0pt, text width=108pt, align=left},
    flow/.style={->, tagcolor},
    flowlabel/.style={font=\scriptsize\itshape, text=tagcolor, inner sep=1pt},
  ]
  \definecolor{tagcolor}{HTML}{1F5FA8}
  \definecolor{reccolor}{HTML}{2E6B48}
  \definecolor{scopefill}{HTML}{E8F1EC}
  \newcommand{\tg}[1]{{\color{tagcolor}#1}}
  \newcommand{\rc}[1]{{\color{reccolor}#1}}

  \node[lanelabel, text width=240pt] at (0,0) {one transaction on a fresh copy of the given state $m^0$};
  \node[box, anchor=north west] (set) at (2pt,-9pt)
    {$\mathit{set}_x$: $d \gets 325$ with the tag \tg{$d$}};
  \node[box, anchor=north west] (delta) at (130pt,-9pt)
    {then the incoming change $\Delta$, if any};
  \draw[->] (set) -- (delta);

  \node[lanelabel] (llabel) at (4pt,-32pt) {recording scope:\\ decisions are recorded};
  \node[lanelabel] (rlabel) at (132pt,-32pt) {JDK, \acrshort{EMF}, Vitruvius:\\ decisions are not recorded};

  \node[box, anchor=north west] (cpr) at (4pt,-56pt)
    {\acrshort{CPR} \texttt{updateDiameter}:\\ radius $\gets$ \tg{$d/2$}};
  \node[box, anchor=north west] (emf) at (132pt,-74pt)
    {\acrshort{CAD} model: radius $=$ \tg{$d/2$}};
  \node[box, anchor=north west] (ocl) at (4pt,-90pt)
    {VitruviusOCL, caliper constraint:\\
     \rc{$27225 \leq$} \tg{$(d/2)\cdot(d/2)$} \rc{is false}\\
     ventilation constraint:\\
     \tg{$d$} \rc{$< 336$ is true}};
  \node[box, anchor=north west] (jdk) at (132pt,-114pt)
    {saving the models: converting \tg{$d$} to text branches on its digits};

  \node[box, anchor=north west, text width=232pt] (pc) at (4pt,-148pt)
    {$\mathit{pc}(325) = \rc{\neg(27225 \leq (d/2)\cdot(d/2))} \wedge \dots \wedge \rc{d < 336}$\\
     verdicts: the caliper constraint and the ventilation constraint hold};

  \begin{scope}[on background layer]
    \node[draw, rounded corners=3pt, fill=scopefill, fit=(llabel)(cpr)(ocl), inner sep=2.5pt] {};
    \node[draw, dashed, rounded corners=3pt, fit=(rlabel)(emf)(jdk), inner sep=2.5pt] {};
  \end{scope}

  \draw[flow] (set.south -| cpr.north) -- (cpr.north);
  \draw[flow] (cpr.east) -| node[flowlabel, pos=0.3, above] {writes} (emf.north);
  \draw[flow] ([xshift=-30pt]emf.south) |- node[flowlabel, pos=0.3, left] {reads} ([yshift=10pt]ocl.east);
  \draw[flow] ([xshift=30pt]emf.south) -- node[flowlabel, right] {saves} ([xshift=30pt]jdk.north);
  \draw[->, reccolor] (ocl.south) -- node[right, font=\scriptsize\itshape, inner sep=1pt] {recorded decisions} (ocl.south |- pc.north);

  \begin{scope}[shift={(4pt,-178pt)}]
    \draw[flow] (0,0) -- (12pt,0);
    \node[anchor=west, inner sep=1pt] at (14pt,0) {flow of a tagged value};
    \node[anchor=west, inner sep=1pt] at (0,-9pt) {\tg{$d/2$}: its expression};
    \draw[->, reccolor] (118pt,0) -- (130pt,0);
    \node[anchor=west, inner sep=1pt] at (132pt,0) {\rc{recorded} branch decision};
    \draw[rounded corners=1pt, fill=scopefill] (118pt,-12pt) rectangle (130pt,-6pt);
    \node[anchor=west, inner sep=1pt] at (132pt,-9pt) {recording scope};
    \draw[rounded corners=1pt, dash pattern=on 2pt off 1pt] (118pt,-21pt) rectangle (130pt,-15pt);
    \node[anchor=west, inner sep=1pt] at (132pt,-18pt) {outside the recording scope};
  \end{scope}
\end{tikzpicture}
  \caption{One execution of ConCón in the running example, with the representative 325 and without an incoming change. ConCón sets $d$ to 325 with the tag $d$ and would apply an incoming change in the same transaction. Tags flow through every class. Only the branch decisions inside the recording scope (the \glspl{CPR}, the Java code that they call and the evaluator) enter the path condition. The dots stand for the comparisons with further cuboids.}
  \label{fig:execution}
\end{figure}

\subsection{Uncertain Attributes as Symbolic Inputs}

ConCón tags each uncertain attribute with the symbolic input of its annotation. The taint tracker carries this tag through the reads, arithmetic operations, method calls, and field accesses of the \glspl{CPR} and of the consistency evaluator.
Thus, ConCón does not need an analysis of which values a \gls{CPR} reads.
In the running example, the \gls{CPR} \texttt{updateDiameter} writes the radius of the brake-disc cylinder, which then carries the expression $d/2$ (Fig.~\ref{fig:execution}).
If neither a \gls{CPR} nor a constraint reads a tag, the tag does not add a branch decision or split a region.
For example, when we also annotate the centering diameter of the brake disc (i.e., the diameter of the central bore that seats the disc on the wheel hub), the \glspl{CPR} and the constraints do not branch on it, so every region spans its whole domain from 164 to 169.
A value that depends on an uncertain attribute only through control flow does not carry a tag.
For instance, a \gls{CPR} may set a flag to 1 if $d \geq 336$ and to 0 otherwise.
The decision on $d$ enters the path condition, so the flag is constant within each region.
Later branches on the flag thus take the same direction for every realization of the region.

An integer attribute with a discrete domain becomes an integer symbolic input bounded by the smallest and largest values in its uncertainty domain.
A floating-point attribute with a continuous domain becomes a real symbolic input bounded by its uncertainty domain.
An uncertainty annotation can reference several attributes as one source of uncertainty (e.g., the X coordinates of several points in a \gls{CAD} model).
Mode~1 shifts all of them by the same offset from their current values.
For such an annotation over floating-point attributes, ConCón introduces one real symbolic input $\delta$ for the shift and tags each attribute with the expression $u + \delta$, where $u$ is its current value.
For example, one annotation shifts the X coordinates of the four bridge points of the caliper (i.e., points on the part of the caliper that spans the disc) by $\delta \in [-5, 5]$.
Two of these coordinates have the current value 165 and carry the expression $165 + \delta$. The other two have the current value 175 and carry $175 + \delta$.
The \emph{bridge constraint} requires $b \geq d/2$ for every bridge coordinate $b$, so the path conditions contain the boundary $165 + \delta \geq d/2$ itself.

\subsection{Recording Branch Decisions}

ConCón builds the path condition of an execution from the branch decisions on tagged values that it records during this execution.
It needs the path condition to delimit the region and derive representatives of unexplored paths by negating single decisions.
ConCón separates the tracking of values from the recording of branch decisions.
Tags flow through every class, including the JDK, \gls{EMF} and Vitruvius, so a value keeps its expression as it moves through the models.
These classes also branch on tagged values, e.g., when they convert an integer attribute to text to serialize a model (Fig.~\ref{fig:execution}, right).
Because such decisions would fill the path condition, ConCón records branch decisions only in the code that decides how the models change and whether they are consistent.
This \emph{recording scope} comprises the generated code of the \glspl{CPR}, the Java code of the environment that the \glspl{CPR} call, and the consistency constraint evaluator (Fig.~\ref{fig:execution}, left).
We assume that the branches outside the recording scope affect neither the models nor the verdicts (assumption A1 in Sect.~\ref{sec:approach:assumptions}).
Under this assumption, a region contains the realizations for which the \glspl{CPR} and the evaluator take the same decisions.

ConCón records branch decisions in the single instrumentation pass of the taint tracker, without code in the \glspl{CPR}.
In this pass, a recent version of Galette with Knarr integration\footnote{\url{https://github.com/neu-se/galette/tree/knarr-integration}} inserts a call to a listener before each branch instruction, which records the branch decision when an operand carries a tag.

\subsection{Executing Paths}
\label{sec:approach:path}
ConCón executes $s(x)$ for the representative $x$ of each path from a fresh copy of the given state.
When an attribute is assigned its current value, \gls{EMF} records no change and Vitruvius runs no \gls{CPR}, so the tag does not reach the derived values.
ConCón therefore starts with the smallest value of each domain, or with the largest if the smallest is the current value.
For example, the first path of the running example has the representative $d = 325$, so ConCón sets the diameter in the copy from its current value 330 to 325.
Vitruvius propagates this change through the \glspl{CPR}, so the derived values carry tags.

Because any \gls{CPR} that an incoming change triggers may read an uncertain attribute, ConCón applies $\mathit{set}_x$ before $\Delta$ in the same transaction (Fig.~\ref{fig:execution}, top).
Vitruvius propagates the two changes in order, so every \gls{CPR} and the evaluator read the tagged values, regardless of which change triggered them.
In the running example, we apply the incoming change that makes the disc unventilated.
The ventilation constraint then holds in the whole domain. The boundary of the caliper constraint stays between 329 and 330.

\subsection{Observed Evaluation of Constraints}

If ConCón treated the evaluator as a black box, it would obtain one verdict per path of the \glspl{CPR}.
This verdict holds for the whole region only if no value that the evaluator reads still varies within the region.
For instance, \texttt{updateDiameter} does not branch on $d$, so a black-box evaluation would report one verdict for all 13 diameters, although the caliper constraint holds only for $d < 330$.
Thus, ConCón runs the unchanged evaluator in the instrumented JVM, with the package of the evaluator in the recording scope.
We call this mechanism \emph{observed evaluation}.
The comparisons of the evaluator then become branch decisions in the path condition.
In the running example, VitruviusOCL records $27225 \leq (d/2) \cdot (d/2)$ for the caliper constraint, together with three comparisons for further cuboids that hold in the whole domain.
For the ventilation constraint, it records $d < 336$ or its negation (Fig.~\ref{fig:execution}, bottom).
In previous work~\cite{hagelUncertainTreeAnalyzingMultiModel2026}, we stated the requirement that an evaluator expose its verdict as a condition on the uncertain attributes under which the constraint holds.
Observed evaluation meets this requirement for VitruviusOCL without a change to the evaluator, because the recorded comparisons form this condition.
An evaluator that runs outside the JVM, such as a simulator, remains a black box.
If it reads a value that varies within a region, the realizations of this region have to be evaluated one by one, as in Mode~1.

\subsection{Structural Uncertainty}
\label{sec:approach:structure}

Some annotations concern the structure of a model, such as the existence of an element or the choice among several referenced elements.
Existence is not a value and cannot carry a tag, but the decision about it can.
Mode~1 enumerates these decisions like attribute values.
ConCón represents each decision by a symbolic input, a decision variable $z \in \{0, 1\}$ for each existence annotation, with 0 for absent, and an index $c \in \{0, \dots, \ell-1\}$ for a choice among $\ell$ alternatives, including Boolean and string choices.
Vitruvius propagates the deletion of an absent element through the \glspl{CPR}, as in Mode~1.
The code of ConCón that applies these decisions lies in the recording scope, so its branches on $z$ and $c$ enter the path condition.
The structure stays concrete within a path, so every feasible structural alternative needs at least one execution of its own, even if no \gls{CPR} reads the decision.
For example, when the existence of a pad-wear sensor is annotated next to the disc diameter, ConCón reports six regions from six executions, three for each of the two alternatives.
Thus, $e$ independent existence decisions can multiply the executions by up to $2^e$.

\subsection{Exploration Loop}
\label{sec:approach:loop}

After each path, ConCón negates the branch decisions of the path one at a time, each together with the decisions before it, and queries the solver for a representative of an unexplored path.
Before it executes a representative, ConCón checks whether the representative satisfies the path condition of an explored path. In this case, it skips the representative.
When no representative is left, ConCón queries the solver for a realization outside all explored regions.
The loop ends when this query does not find a realization, when the loop reaches a bound on the number of paths, or when the check before each execution places the realization that the query finds in an explored region (a \emph{gap}).

ConCón expects a representative that it derives by negating a decision to follow the decisions before the negated one and then the negated decision.
After its execution, ConCón checks this expectation (the \emph{re-execution check}) and counts a divergence if the region of the new path contains realizations that violate it.
A divergence shows that the execution left the predicted path, e.g., because a branch outside the recording scope decided the path or a value lacked its tag.
A solver query that ends with UNKNOWN (i.e., the solver decides neither satisfiable nor unsatisfiable, for example at its time limit) does not yield a representative, so a branch decision may stay unexplored.
Thus, the result reports the exploration as complete only if the final query proved that no realization lies outside all explored regions, neither a gap nor a divergence occurred and the loop did not reach the bound.
The result lists the UNKNOWN answers by the kind of query.
A complete exploration thus means that the recorded path conditions cover the domain, so a branch decision that is not recorded (e.g., after a lost tag) can still yield a wrong verdict.

In the running example, negating the caliper decision of the first execution with $d = 325$ yields the representative 331 (framed in Fig.~\ref{fig:overview}).
Negating the ventilation decision of the second execution yields 336.
All other negations lead outside the domain or into explored regions.
The solver then proves that no realization of the domain lies outside the three regions, so ConCón stops after three executions and reports the exploration as complete.

\subsection{Assumptions}
\label{sec:approach:assumptions}

We make five assumptions about the symbolic execution of the \glspl{CPR} and the constraints.
\begin{description}
  \item[A1 (Recorded control)] We assume that an uncertain value affects which path the \glspl{CPR} and the evaluator take only through branch decisions in the recording scope.
In particular, we assume that no branch outside the recording scope that affects the models or the verdicts depends on an uncertain value (e.g., the comparison of keys in a hash-map lookup with an uncertain key).
We also assume that no uncertain value selects an element as an index and that no uncertain value causes an exception (e.g., a division by zero), because neither case involves a branch instruction that would add a decision to the path condition.
  \item[A2 (Real arithmetic)] We assume that the floating-point arithmetic of the \glspl{CPR} and of the evaluator agrees with arithmetic over the reals and does not yield an infinite or undefined value.
  Because this agreement fails within the rounding error of a boundary, a boundary of a real symbolic input is exact only up to the rounding error of the computation that leads to it.
  \item[A3 (Integer arithmetic)] We assume that no operation on a tagged integer overflows for any realization of a region.
  ConCón checks A3 for the representative only.
  \item[A4 (Tags)] We assume that every value computed from an uncertain attribute carries a tag whose expression yields this value for every realization of the region.
  Thus, a library method that computes outside the tracked arithmetic (e.g., on the bit pattern or the decimal digits of a value) needs a symbolic model (i.e., a rule that gives the result an expression over the argument, such as $\mathit{round}(a)$).
  \item[A5 (Determinism)] We assume that two executions with the same realization and the same incoming change follow the same path and yield the same verdicts, independently of earlier executions and of object addresses.
\end{description}
Similar conditions limit concolic execution in general, where uninstrumented library code, floating-point operations, arithmetic overflow, untracked data flows and exceptions cause missed paths~\cite{cadarSymbolicExecutionSoftware2013,baldoniSurveySymbolicExecution2018}.

Under these assumptions, the regions that ConCón reports have the following properties.

\paragraph{Proposition 1 (Correctness of the regions).}
Let $P$ be the paths that the exploration loop returns, with representatives $x_p$.
Under A1 to A5 and order independence,
(i) $v(y) = v(x_p)$ for every $p \in P$ and every $y \in R(x_p)$,
(ii) $R(x_p) \cap R(x_q) = \emptyset$ for all $p, q \in P$ with $p \neq q$, and
(iii) $\bigcup_{p \in P} R(x_p) = D$ if ConCón reports the exploration as complete.
Parts (ii) and (iii) also require that the answers of the solver are correct for our encoding of the arithmetic.
In particular, the check before each execution has to recognize every representative that lies in an explored region.

\emph{Proof sketch.}
For (i), the executions with $x_p$ and with $y$ apply the same edits, because $\mathit{pc}(x_p)$ fixes the structural decisions (Sect.~\ref{sec:approach:structure}). They record the same predicate at every branch on a tagged value (A2 to A4). Because $y$ satisfies $\mathit{pc}(x_p)$, both take the same direction.
By A1, no other step that affects the models or the verdicts depends on a tagged value. Thus, both executions follow the same path and yield the same verdicts.
For (ii), the one execution of a realization in two regions would follow both paths by the argument for (i) and A5. The two paths would then coincide, so the later representative would lie in the earlier region, which the check before each execution excludes.
Part (iii) follows from the solver query that ends the loop.
The replication package contains the full formalization, a proof of (ii) and (iii) in Lean~4 that assumes the argument for (i), and a check of this argument for the Java-like language Jinja~\cite{kleinMachinecheckedModelJavalike2006} in Isabelle/HOL.

\section{Regions as Results}
\label{sec:results}

ConCón reports its result as a set of regions.
A region $R(x)$ is the set of realizations that satisfy the path condition of its representative $x$ (Sect.~\ref{sec:approach:overview}).
Each region has an \emph{extent}, a formula that conjoins the uncertainty domain with the path condition of the path.
For example, the path of the running example with the representative 331 has the path condition $27225 \leq (d/2) \cdot (d/2) \wedge d < 336$ (Fig.~\ref{fig:overview}).
Together with $325 \leq d \leq 337$, it forms the extent of the region from 330 to 335.

\paragraph{Bounds and slices.}
To display results and provide probabilities, ConCón derives \emph{bounds} from the extent (i.e., the smallest and largest value of each symbolic input) after the exploration.
A solver check decides whether the extent equals the \emph{box} of its bounds (i.e., the product of their intervals).
If the path condition multiplies or divides two terms over symbolic inputs, ConCón approximates the bounds of a real symbolic input by bisection (i.e., a binary search to $10^{-5}$ of the domain width).
A bisected bound, or one whose solver query fails, is an outer bound, which ConCón marks as approximate.
However, the verdicts and the membership of each realization follow from the path condition, because ConCón uses the bounds for reporting only.
Where a boundary such as $165 + \delta \geq d/2$ couples an integer and a real symbolic input, the extent is not a box, so ConCón reports one real interval per value of the integer input (a \emph{slice}).
For $d = 332$, the bridge constraint holds in the slice $\delta \in [1, 5]$. Its lower end is closed.
Slicing adds solver queries for each value of the integer input and leaves the number of executions unchanged.

\paragraph{Affected model elements.}
After the execution of a path, ConCón reads the tag of every single-valued numeric attribute in the models from the taint tracker.
Each attribute whose value carries a tag is an \emph{affected model element} of the region.
ConCón reports it with the expression of its tag over the symbolic inputs.
ConCón identifies the element by its metamodel, its class and its identifier attribute.
For the brake disc, every region lists the radius of the brake-disc cylinder with the expression $d/2$ and the \gls{CAD} parameter \texttt{Diameter} with the expression $d$.

\paragraph{Probabilities.}
The uncertainty metamodel of UncertainTree does not represent distributions yet.
Thus, we assume that every value of a domain is equally likely and that the uncertain attributes are independent of each other.
Under this assumption, the probability of a region is the share of the uncertainty domain that it covers.
For an integer symbolic input, this share is the number of values in the region divided by the number in the domain, and for a real symbolic input the length of the interval divided by the width of the domain.
For a box, ConCón multiplies the shares of its intervals. A sliced region sums its slices weighted by the share of their integer values.
A region does not get a probability if its extent is neither a box nor sliced, because its share would need model counting.
We call a region consistent if all constraints hold in it.
For instance, the three regions of the running example have probabilities $5/13$, $6/13$ and $2/13$, so the models are consistent with probability $5/13$.

\paragraph{Merged regions.}
Two paths can differ in a branch decision that affects neither the models nor the verdicts.
For example, a \gls{CPR} that writes a value only if it differs from the stored one separates the current value of an uncertain attribute from the values around it.
Thus, for reporting, ConCón adds each region, in the order of the paths, to the first merged region that has equal verdicts and whose first region yields the same state of the \gls{VSUM} for every realization of the added region.
Where the path of the current value leaves a stored value in place and another path writes an expression, the solver decides whether the two are equal for every realization of the added region.
Because ConCón compares an added region only with the first region of each merged region, the number of merged regions can depend on the order of the paths.
The extent of a merged region is the disjunction of the extents of its regions.
Grouping the merged regions by their verdicts yields the consistent share of the uncertainty domain.

\section{Implementation}
\label{sec:implementation}

Our implementation builds on the integration of Galette and Knarr that was developed for CoCoPath~\cite{jiangCoCoPathConcolicExploration2026}. We extended this toolchain with additional instrumentation required for ConCón.\footnote{\url{https://github.com/AnneKoziolek/galette-concolic-model-transformation}, \url{https://github.com/AnneKoziolek/knarr} and \url{https://github.com/AnneKoziolek/green-solver}.}
Z3 runs in a separate process with a time limit of 30\,s per query and of 2\,s per bisection step.
ConCón encodes an integer symbolic input and the result of a conversion from a real to an integer value as mathematical integers.
These terms agree with the Java values as long as no operation on a tagged value overflows (assumption A3, Sect.~\ref{sec:approach:assumptions}).
The listener checks the concrete operands of each executed path for overflow. Java wraps the concrete result, so only the expression of an overflowed result disagrees with the execution. ConCón therefore marks the region as approximate when such an expression occurs in the path condition or in the expression of an affected model element.
ConCón also lists for each region the uncertain attributes that occur neither in its path condition nor in the expression of an affected model element, because a branch on such an attribute may not have been recorded.
Galette keeps the tags of \texttt{BigDecimal} values in a table that the garbage collector clears. ConCón marks a region as approximate if this table lost a tag during its path.

When a representative assigns an attribute its current value (Sect.~\ref{sec:approach:path}), ConCón first sets the attribute to an intermediate value without recording and then back to its current value with its tag.
Because the branch decisions of the way back hold only for the current value, ConCón adds to the path condition of such a round-trip path that the attribute has its current value.
The round trip yields $s(x)$ if changing uncertain attributes to other values and back restores the given state (R1) and if a \gls{CPR} that runs for an unchanged value leaves the models as they are (R2).
ConCón checks R1 after each round trip on the single-valued attributes. We assume R2. If the check fails, ConCón executes the path again on a fresh copy without the round trip and adds this condition as well.
R1 and R2 concern consistency with the \glspl{CPR} (Sect.~\ref{sec:background:vitruvius}), so they do not require that the given state satisfies the constraints, which the disc with the diameter 330\,mm violates.
The region of a path that changes an attribute can contain a realization with the current value of this attribute. This realization can also lie in the region of a round-trip path (e.g., 330 in the regions of 331 and of a round trip at 330).
After the exploration, ConCón therefore adds the negated path condition of a round-trip path to every other region that intersects its region. Thus, the round-trip path keeps the realizations at the current values, the regions stay disjoint as in part (ii) of Proposition~1, and their union does not change.

ConCón runs as a worker in an instrumented JVM and returns the regions as JSON, so that the modeling environment stays in a plain JVM.
The core of ConCón depends only on \gls{EMF} and reaches Vitruvius and the evaluator through a backend interface.
The core and the UncertainTree backend are available on GitHub.\footnote{\url{https://github.com/AnneKoziolek/uncertaintree-mode2}}

\paragraph{Library models.}
Some library methods compute on the representation of a value, such as its bit pattern or its decimal digits (assumption A4).
For the two brake systems, we added symbolic models of \texttt{Math.round}, \texttt{Double.compare}, decimal arithmetic and rounding with \texttt{BigDecimal}, and the \texttt{instanceof} instruction to the taint tracker.
The model of decimal rounding treats rounding to a fixed number of significant digits as the identity, so the regions are correct only where this rounding does not change a verdict.

\section{Evaluation}

To evaluate ConCón, we compare it with the exhaustive enumeration of Mode~1, with sampling methods from systems engineering and with a zonotope representation.
We ask four research questions.

\begin{description}
  \item[RQ1 (Correctness)] Do the regions of ConCón give the same verdict per constraint as Mode~1 for every enumerated realization?
  \item[RQ2 (Cost)] How do the number of concrete executions and the runtime of ConCón compare with Mode~1 for growing domains?
  \item[RQ3 (Comparison)] What do sampling methods and a zonotope representation yield on the same scenarios, with how many evaluations and with which additional input?
  \item[RQ4 (Necessity)] Do the mechanisms that are specific to consistency preservation change the results of ConCón?
\end{description}

\subsection{Scenarios and Setup}
\label{sec:evaluation:setup}

\begin{table}[t]
  \centering
  \caption{Scenarios, and for RQ1 the realizations that Mode~1 enumerates, the executions of ConCón, each of which yielded one region, and the per-constraint verdicts compared with Mode~1.}
  \label{tab:scenarios}
  \compacttable\setlength{\tabcolsep}{3pt}
  \begin{tabularx}{\columnwidth}{@{}l>{\raggedright\arraybackslash}Xrrr@{}}
    \toprule
    Scenario & Uncertainty & Realizations & \shortstack[r]{Executions\\(= regions)} & \shortstack[r]{Verdicts\\(wrong)} \\
    \midrule
    CPS-1 & disc diameter & 13 & 3 & 39 (0) \\
    CPS-1C & CPS-1 and centering diameter & 78 & 3 & 234 (0) \\
    W1--W7 & CPS-1 and CPS-1C, widened & 41--4141 & 3--5 & 17\,931 (0) \\
    CPS-2 & discrete range, single value & 13 & 3 & 39 (0) \\
    CPS-3 & two diameters, real bridge shift & 1008 & 2 & 1008 (0) \\
    CPS-4 & discrete, continuous & 273 & 6 & 819 (0) \\
    CPS-5 & discrete, existence & 26 & 6 & 78 (0) \\
    CPS-6 & discrete, Simulink parameter & 260 & 3 & 780 (0) \\
    CPS-7 & discrete, string choice & 16 & 4 & 48 (0) \\
    CPS-8 & all of CPS-2 to CPS-7, Boolean & 1280 & 16 & 3840 (0) \\
    T & disc diameter, guarded \gls{CPR} & 56 & 5 & 280 (0) \\
    K & T with catalog model & 56 & 5 & 280 (0) \\
    E1 & disc radius, two \glspl{CPR} & 25 & 4 & 25 (0) \\
    E2 & disc radius & 25 & 6 & 200 (0) \\
    E3 & disc radius, mounting radius & 625 & 41 & 5000 (0) \\
    \bottomrule
  \end{tabularx}
\end{table}

Table~\ref{tab:scenarios} lists the scenarios.
For CPS-1 to CPS-8, we re-used the scenarios of the UncertainTree pre-study~\cite{hagelUncertainTreeAnalyzingMultiModel2026}, whose brake models stem from~\cite{hagelExplainabilityAutomatedCrossDomain2025}.
CPS-1 is the running example.
CPS-1C, which we derived from CPS-1, adds the centering diameter with the domain 164 to 169.
In both scenarios, three constraints check that \gls{CAD} shapes of different components do not intersect and that overly large discs are not ventilated.
CPS-3 annotates the diameter with the domain 328 to 335, the centering diameter with the domain 164 to 169, and a real shift between $-5$ and $5$ of the four caliper bridge coordinates.
Its constraint requires every bridge coordinate to be at least half the diameter.
In the scenarios W1 to W7, we widen the diameter and centering-diameter domains of CPS-1 and CPS-1C in seven steps from 41 to 4141 realizations.
These are sub-scenarios to analyze scalability.
CPS-2 adds a second annotation that admits a single value.
CPS-4 to CPS-7 each add an annotation of another kind: a continuous caliper coordinate, the existence of a pad-wear sensor, a numeric parameter of an additional Simulink model, and a string choice for the brake pad order number.
CPS-8 combines all of these with a Boolean choice.

To include a \gls{CPR} that branches on the uncertain value, we derived the scenarios T and K from CPS-1 with a wider diameter domain of 295 to 350\,mm.
Here, a \gls{CPR} selects the disc thickness from three available classes by the diameter (20\,mm below 300\,mm, 23\,mm below 340\,mm and 28\,mm otherwise, as illustrative values).
Two further constraints bound the thickness from below and by the caliper.
In scenario~T, the thresholds are literals in the \gls{CPR}.
In scenario~K, the \gls{CPR} looks up the classes in a catalog model of available discs.

Scenarios E1 to E3 use a second brake system, which another team of our research project developed independently of ConCón and of the first system.
It has its own metamodels and connects a \gls{CAD} model, a SysML model, a simulation model, a product model, and a bill of materials through \glspl{CPR}.
This system lacks uncertainty annotations, so we added annotation models for the brake disc radius (0.13 to 0.25\,m) and the caliper mounting radius (0.08 to 0.20\,m).
In E1, we added a constraint to the simulation model requiring a radius below 0.2\,m, so the uncertainty on the \gls{CAD} model reaches the constraint across two \glspl{CPR}.
In E2 and E3, we added a constraint that the brake pad lies on the disc face, which the system enforces only in Java code outside its \glspl{CPR}, and evaluated it with seven system constraints.

We ran Mode~1 and ConCón with OpenJDK 21 in a Docker container in a Linux VM (6 virtual CPUs, 16\,GB of memory) on a MacBook Pro with an Apple M5 Max (18 cores) and 64\,GB of memory.
Mode~1 runs in a plain JVM and ConCón in the instrumented one.
For RQ2, we ran Mode~1 once and ConCón three times per scenario on an otherwise idle machine.
To compare a region of ConCón with a realization of Mode~1, our tests look up the region that contains the realization in its extent.
In addition, an independent check evaluates the path condition of every region at the realization using exact rational arithmetic, without the ConCón code or solver.
All setup scripts, results and tests are available in our replication package.\footnote{\url{https://gitlab.kit.edu/anne.koziolek/concon-ecmfa-2027-replication} and the sources of ConCón at \url{https://gitlab.kit.edu/anne.koziolek/concon-ecmfa-2027-tool}.  The part of the second system that E1 to E3 need is not yet public. We will release it as soon as the other KIT institutes involved have approved it.}

\subsection{Baselines}

Mode~1 serves as the oracle for RQ1 and as the cost baseline for RQ2.
It enumerates each realization of the annotated domains, propagates it through the unchanged \glspl{CPR}, and evaluates the unchanged constraints.
For real-valued domains, it enumerates a grid with step 0.5, and for E1 to E3 a decimal grid with step 0.005\,m.
To compare ConCón with systems engineering practice, we implemented two sampling methods that use Mode~1 as a black box.
The first draws uniform random samples and estimates the boundary between consistent and inconsistent samples.
The second computes a solution box with the algorithm described by \citet{graffComputationSolutionSpaces2016}, which grows a box, samples it, and trims inconsistent samples.
As in their algorithm, our implementation stops when a sample of 100 points in the box does not contain an inconsistent point.
By the Bayesian bound that they use, at least 97\,\% of the box is then consistent with a probability of 95\,\%.
However, our implementation simplifies their adaptive growth and trimming to a growth at a fixed rate for 15 iterations and a greedy trim.
As a third baseline, we use the zonotope representation of \citet{makelburgEstimatingInconsistencyResponse2026}, which we implemented with the CORA toolbox in MATLAB.
We restated the \glspl{CPR} of CPS-1, CPS-1C, and CPS-3 as affine maps, and we represented the constraints that read uncertain values as half-spaces.
We classified every realization of Mode~1 by its membership in these sets.

\subsection{Results}

\paragraph{RQ1 (Correctness).}
ConCón agreed with Mode~1 for every enumerated realization of every scenario (Table~\ref{tab:scenarios}).
Our test harness found every realization that Mode~1 enumerated in exactly one region of ConCón, with the same verdict for each constraint.
The independent check confirmed the agreement.
In no scenario did the re-execution check (Sect.~\ref{sec:approach:loop}) report a divergence or a solver query end with UNKNOWN.
In the first brake system, no operation on a tagged integer overflowed.
For CPS-1 and CPS-1C, the probabilities that ConCón computed from the bounds equaled the share of enumerated realizations in each region.
In CPS-3, the reported boundary per diameter was $\delta = d/2 - 165$, closed on the consistent side, which is the boundary that the constraint defines analytically.
Because $d/2$ falls on the grid of step 0.5, Mode~1 also evaluated the realizations on this boundary, so the comparison covered its closed side.

In CPS-8, the existence, Boolean, and string decisions together with the value regions led to 16 executions for 1280 realizations.

In scenario~T, ConCón reported five regions for the diameters 295 to 350.
The guard of the \gls{CPR} yields the boundaries 300 and 340, the caliper constraint yields 330, and the ventilation constraint yields 336.
Thus, branch decisions of a \gls{CPR} and of the evaluator delimit the regions together.

In E1, ConCón reported consistency up to a radius of 0.2 and inconsistency from 0.2 on.
Among the affected model elements (Sect.~\ref{sec:results}), the values in the SysML and the simulation model carried the expression of the \gls{CAD} radius, so the boundary on the third model was found from a source on the first model.
In E2, ConCón reported that the added constraint holds for disc radii from $0.12 + \sqrt{0.0032}/2$ on, which is the boundary that this constraint defines.
In E1 and E2, where only the added constraints changed their verdict, ConCón merged the regions into two merged regions each, one consistent and one inconsistent.
For the merge in E1, the solver proved that the rounded diameter in the product model equals the stored 300\,mm for all radii in the region where the \gls{CPR} does not rewrite it.
In E3, ConCón merged the 41 regions into five merged regions with four combinations of verdicts, because the system's caliper constraint also varies.
Two of these merged regions have the same verdicts and stay apart, because the solver found realizations for which their recorded values differ.
To test the regions between the grid points, we executed Mode~1 at 1791 further realizations of E1 to E3. They lie inside each region, at distances of $10^{-8}$ to $10^{-4}$\,m on both sides of each boundary between two regions, and at random positions in the domain. Mode~1 gave the verdicts of the region that contains each of them, also at the 530 realizations in the 16 regions of E3 that contain no grid point.
Under A1 to A5, the final solver query of ConCón showed that the regions also cover the domain between the grid points.

\paragraph{Observed limits.}
ConCón kept one dimension at its current value, namely the Simulink parameter of CPS-6 and CPS-8, because the Simulink model stores the number as text.
In both scenarios, this parameter does not change any verdict, so the agreement covers all realizations.
The second system stores such numbers as text as well.
Where two paths differ in a text, the merge lets a number in it stand for the expression of a tagged attribute with the same value in the same path, which is a heuristic.
For CPS-4 and CPS-8, ConCón does not report region probabilities, because it approximates their bounds by bisection (Sect.~\ref{sec:results}).
The bounds of some regions of E1 and E2 are outer bounds, which overlap the bounds of the neighboring region by less than $10^{-6}$\,m.
In 41 of the 51 regions of E1 to E3, an integer operation on a tagged value overflowed (a violation of A3), always first in the computation of a hash code.
In none of these regions did the expression of an overflowed result reach the path condition or an affected model element.
In 37 of the 51 regions, Galette had lost the tag of a \texttt{BigDecimal} value (a violation of A4), so ConCón marked them as approximate.
The set of these regions varied between two runs of E1 to E3, which gave the same regions and verdicts.
None of the regions with a lost tag gave a wrong verdict at the enumerated or the 1791 further realizations.
Three representatives of E3 lie one rounding error outside their own region, in a region with the same verdicts (a violation of A2).
Three constraints of the second system compare values by equality that the system rounds to twelve significant digits, so ConCón's verdicts on these constraints hold only for decimal inputs such as those that engineers enter (a limit of A4).

\paragraph{RQ2 (Cost).}
Table~\ref{tab:g3} shows the cost of both modes when the domains grow.
Mode~1 needed about 0.09\,s per realization and grew linearly with their number, up to 373\,s for 4141 realizations.
ConCón needed three concrete executions for every domain except W4, the widest diameter domain, where two additional boundaries of the caliper constraint split the domain into five regions.
Once the JVM was warm, an analysis of ConCón took between 0.72 and 1.02\,s in the median.
On the largest scenario, ConCón was more than 480 times faster than Mode~1.
However, the first analysis in a fresh JVM (CPS-1C, which ran before all others) took 55\,s, because Galette instruments the classes when they are loaded.
For CPS-1 with 13 realizations, both modes took about a second (1.2\,s for Mode~1 and 1.0\,s for the analysis of ConCón).

\begin{table}[t]
  \centering
  \caption{Cost of Mode~1 and ConCón for growing domains (Queries: solver queries of ConCón; ConCón: median of three runs in a warm JVM).}
  \label{tab:g3}
  \compacttable
  \begin{tabularx}{\columnwidth}{@{}l*{7}{>{\raggedleft\arraybackslash}X}@{}}
    \toprule
    Scenario & W1 & W2 & W3 & W4 & W5 & W6 & W7 \\
    \midrule
    Diameter & $\pm 20$ & $\pm 50$ & $\pm 100$ & $\pm 200$ & $\pm 10$ & $\pm 20$ & $\pm 50$ \\
    Centering & & & & & $\pm 5$ & $\pm 10$ & $\pm 20$ \\
    Realizations & 41 & 101 & 201 & 401 & 231 & 861 & 4141 \\
    Mode~1 (s) & 3.8 & 9.3 & 18.4 & 36.3 & 21.2 & 78.1 & 372.5 \\
    Executions & 3 & 3 & 3 & 5 & 3 & 3 & 3 \\
    Queries & 71 & 78 & 84 & 155 & 92 & 104 & 117 \\
    ConCón (s) & 0.72 & 0.74 & 0.74 & 1.02 & 0.77 & 0.77 & 0.77 \\
    \bottomrule
  \end{tabularx}
\end{table}

In the second brake system, ConCón was slower than Mode~1 (3, 4 and 17 minutes for E1 to E3, where Mode~1 took 11\,s, 11\,s and 308\,s without the start of its JVM).
After the first path, each path took 20 to 23\,s on average, because every transaction propagates through five models in the instrumented JVM.
Most paths of E3 differ only in branch decisions that do not change a verdict, such as a rounding guard in a \gls{CPR} and the round trips at the current values (13 of 41 paths).

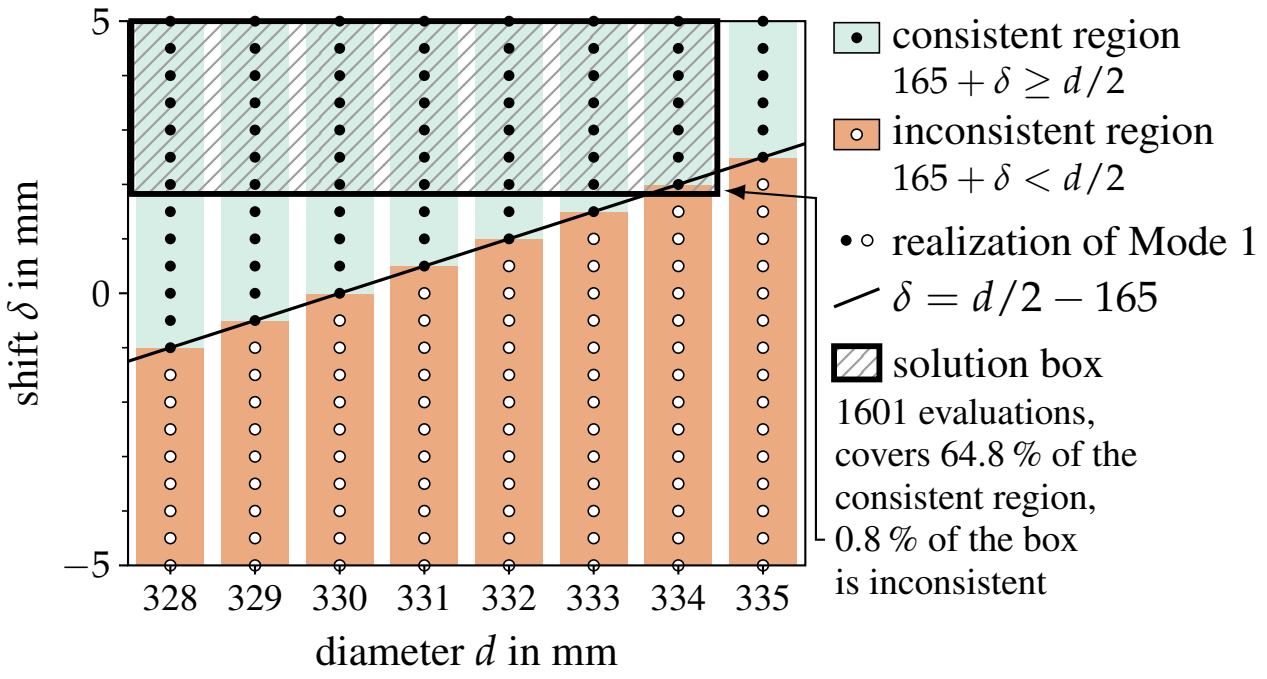
\begin{figure}[t]
  \centering
  \begin{tikzpicture}[x=1cm, y=1cm, font=\footnotesize, >=latex]
  \definecolor{fcHolds}{RGB}{214,238,229}
  \definecolor{fcFails}{RGB}{236,170,128}
  \path[use as bounding box] (0,0.08) rectangle (8.4,4.45);

  \foreach \i in {0,...,7} {
    \fill[fcFails] (1.03+0.56*\i-0.224,0.75) rectangle (1.03+0.56*\i+0.224,2.19+0.18*\i);
    \fill[fcHolds] (1.03+0.56*\i-0.224,2.19+0.18*\i) rectangle (1.03+0.56*\i+0.224,4.35);
  }

  \path[pattern=north east lines, pattern color=black!38]
    (0.772,3.207) rectangle (4.648,4.35);

  \draw[line width=0.6pt] (0.75,2.10) -- (5.23,3.54);

  \foreach \i in {0,...,7} {
    \foreach \j in {0,...,20} {
      \pgfmathtruncatemacro{\holds}{(\j >= 8+\i) ? 1 : 0}
      \ifnum\holds=1
        \fill (1.03+0.56*\i,0.75+0.18*\j) circle (0.036);
      \else
        \draw[line width=0.3pt, fill=white] (1.03+0.56*\i,0.75+0.18*\j) circle (0.036);
      \fi
    }
  }

  \draw[line width=1.1pt] (0.772,3.207) rectangle (4.648,4.35);

  \draw[line width=0.4pt] (0.75,0.75) rectangle (5.23,4.35);
  \foreach \v [count=\i from 0] in {328,...,335} {
    \draw[line width=0.4pt] (1.03+0.56*\i,0.75) -- (1.03+0.56*\i,0.69);
    \node[font=\scriptsize, anchor=north, inner sep=0pt] at (1.03+0.56*\i,0.63) {\v};
  }
  \foreach \v/\y in {-5/0.75, 0/2.55, 5/4.35} {
    \draw[line width=0.4pt] (0.75,\y) -- (0.69,\y);
    \node[font=\scriptsize, anchor=east, inner sep=0pt] at (0.64,\y) {$\v$};
  }
  \foreach \y in {1.11,1.47,1.83,2.19,2.91,3.27,3.63,3.99} \draw[line width=0.3pt] (0.75,\y) -- (0.71,\y);
  \node[anchor=north, inner sep=0pt] at (2.99,0.30) {diameter $d$ in mm};
  \node[rotate=90, anchor=south, inner sep=0pt] at (0.16,2.55) {shift $\delta$ in mm};

  \fill[fcHolds] (5.42,4.14) rectangle (5.72,4.34);
  \draw[line width=0.3pt] (5.42,4.14) rectangle (5.72,4.34);
  \fill (5.57,4.24) circle (0.036);
  \node[anchor=west, inner sep=0pt] at (5.80,4.24) {consistent region};
  \node[anchor=west, inner sep=0pt, font=\scriptsize] at (5.80,3.95) {$165 + \delta \geq d/2$};

  \fill[fcFails] (5.42,3.50) rectangle (5.72,3.70);
  \draw[line width=0.3pt] (5.42,3.50) rectangle (5.72,3.70);
  \draw[line width=0.3pt, fill=white] (5.57,3.60) circle (0.036);
  \node[anchor=west, inner sep=0pt] at (5.80,3.60) {inconsistent region};
  \node[anchor=west, inner sep=0pt, font=\scriptsize] at (5.80,3.31) {$165 + \delta < d/2$};

  \fill (5.50,2.90) circle (0.036);
  \draw[line width=0.3pt, fill=white] (5.64,2.90) circle (0.036);
  \node[anchor=west, inner sep=0pt] at (5.80,2.90) {realization of Mode~1};

  \draw[line width=0.6pt] (5.42,2.46) -- (5.72,2.58);
  \node[anchor=west, inner sep=0pt] at (5.80,2.52) {$\delta = d/2 - 165$};

  \path[pattern=north east lines, pattern color=black!38] (5.42,1.98) rectangle (5.72,2.20);
  \draw[line width=1.1pt] (5.42,1.98) rectangle (5.72,2.20);
  \node[anchor=west, inner sep=0pt] at (5.80,2.09) {solution box};
  \node[anchor=north west, inner sep=0pt, font=\scriptsize, align=left] at (5.42,1.86)
    {1601 evaluations,\\covers 64.8\,\% of the\\consistent region,\\0.8\,\% of the box\\is inconsistent};
  \draw[->, line width=0.4pt] (5.36,0.92) -- (5.30,0.92) -- (5.30,3.18) -- (4.69,3.23);
\end{tikzpicture}
  \caption{CPS-3 over the diameter $d$ and the shift $\delta$. ConCón returns two regions with the boundary $\delta = d/2 - 165$, which belongs to the consistent region. The solution box of the sampling baseline misses part of the consistent region.}
  \label{fig:cps3}
\end{figure}

\paragraph{RQ3 (Comparison).}
The domain of CPS-1 has 13 realizations, which Mode~1 enumerates directly.
Thus, we report the sampling baselines on CPS-3, whose domain is real-valued.
Uniform random sampling with 1000 samples estimated the boundary for every diameter within 0.036\,mm.
With 100 samples, the error was up to 0.84\,mm.
The solution box of \citet{graffComputationSolutionSpaces2016} used 1601 evaluations.
It covered 64.8\,\% of the consistent region, because the region is a diagonal band that a box cannot represent (Fig.~\ref{fig:cps3}).
Furthermore, 0.8\,\% of the box was inconsistent.
ConCón needed two executions for CPS-3 and reported the exact boundaries.

The zonotope baseline agreed with Mode~1 for every realization of CPS-1, CPS-1C and CPS-3.
Its analysis took at most 0.026\,s per scenario in the median of five runs in MATLAB Online (R2026b), a cloud service whose machine configuration we do not know.
However, it needed affine rules, which a \gls{LLM} derived from the \glspl{CPR} and the constraint (three for CPS-3).
For CPS-1, we also had to linearize the caliper constraint, which compares squared distances, into the bound $d/2 < 165$ on the radius.
Furthermore, the LLM had to establish that the comparisons with the other cuboids hold for every radius in the domain.
One author reviewed these rules with an independent implementation.
ConCón derives these relations from the executed \glspl{CPR} and evaluator, so its results could replace this restatement.

\paragraph{RQ4 (Necessity).}
We switched off one mechanism at a time and compared the result with Mode~1 on CPS-1 and CPS-3 (Table~\ref{tab:ablation}).
When ConCón executes the current value as the only representative and without the round trip, no \gls{CPR} runs.
ConCón then reported the verdict of the given state for the whole domain, which was wrong for 5 of 13 realizations in CPS-1 and for 552 of 1008 enumerated realizations in CPS-3.
ConCón did not detect this error and reported the exploration as complete, because no recorded branch decision depended on the uncertain value.
However, it listed the uncertain attributes as occurring neither in a path condition nor in an expression (Sect.~\ref{sec:implementation}).
With a black-box evaluator, the verdict changes inside the single path of the \glspl{CPR}, so the result was wrong for 7 of 13 realizations in CPS-1 and for 455 of 1008 enumerated realizations in CPS-3.
This variant reports the given state as a region of its own, so the realization at the current values was not wrong.
When every class records its branch decisions, one transaction in CPS-1 produced about 14\,100 branch decisions.
The connection to the solver failed while the engine serialized this path condition.
Thus, concolic execution of the \glspl{CPR} alone does not yield correct regions for uncertain attributes.

\begin{table}[t]
  \centering
  \caption{Ablations against Mode~1 (enumerated realizations that a variant reports as consistent although they are inconsistent, or the other way round).}
  \label{tab:ablation}
  \compacttable
  \begin{tabularx}{\columnwidth}{@{}Xrrrr@{}}
    \toprule
    & \multicolumn{2}{c}{CPS-1 (13 realizations)} & \multicolumn{2}{c}{CPS-3 (1008 realizations)} \\
    Variant & executions & wrong & executions & wrong \\
    \midrule
    ConCón & 3 & 0 & 2 & 0 \\
    current value, no round trip & 1 & 5 & 1 & 552 \\
    black-box evaluator & 1 & 7 & 1 & 455 \\
    no recording scope & \multicolumn{2}{c}{solver input fails} & \multicolumn{2}{c}{not run} \\
    \bottomrule
  \end{tabularx}
\end{table}

\subsection{Threats to Validity}

Mode~1 shares the \glspl{CPR} and the OCL evaluator with ConCón, so a fault in a \gls{CPR} would affect both verdicts alike.
Moreover, a grid cannot reveal a wrong boundary between two grid points of a real-valued domain.
Thus, we also compared the boundary of CPS-3 with its analytical solution and executed Mode~1 at 1791 further realizations of E1 to E3 (RQ1).
The regions are correct under the assumptions of Proposition~1 (Sect.~\ref{sec:approach:assumptions}) and, for realizations at a current value, under the round-trip properties R1 and R2 (Sect.~\ref{sec:implementation}). Our tests check these assumptions only at the realizations that they execute.
All scenarios stem from the brake domain and use small sets of \glspl{CPR}, which limits external validity.
ConCón requires that incremental model transformations propagate changes between the models, that these transformations and the constraint evaluator are executable programs that a taint tracker can instrument, and that the uncertain attributes and their domains are known.
Under the assumptions A1 to A5, we expect ConCón to be applicable to other transformation engines and evaluators on \gls{EMF} and the JVM that meet these requirements, such as incremental tools for triple graph grammars~\cite{leblebici_comparison_2014}, each with its own recording scope and library models.
We have not evaluated this expectation.

\section{Related Work}

\paragraph{Uncertainty in model-driven engineering.}
Partial models annotate model elements as \emph{maybe} and restrict their combinations by a propositional formula~\cite{famelisPartialModelsModeling2012}.
Lifted graph-rewriting transformations apply existing rules to all alternatives at once~\cite{famelisTransformationModelsContaining2013}.
In bidirectional transformations, a change propagated backwards can have several consistent source models, which \citet{eramo_managing_2015} represent as one model with structural alternatives.
However, attribute values in these approaches vary only over enumerated alternatives.
ConCón covers integer and real attribute domains and imperative rules.
UReal and UBoolean extend the OCL datatypes Real and Boolean with measurement uncertainty and confidence~\cite{bertoaExpressingMeasurementUncertainty2018}.
Their operations implement the propagation formulas, so a modeler only changes the types of the attributes.
A comparison of uncertain values returns the probability of its outcome as an uncertain Boolean.
Thus, a rule guard over uncertain values yields one probability for one result~\cite{burguenoExpressingConfidenceModels2018}.
ConCón splits the uncertainty domain at such a guard and reports both outcomes as regions with their extents.

\paragraph{Consistency under uncertainty in multi-model environments.}
\citet{jongelingUncertaintyawareConsistencyChecking2023} attach degrees of doubt to model elements, propagate them along the correspondences that consistency rules imply and use them to prioritize inconsistencies.
UnCertaGator propagates uncertainty annotations as metadata along the correspondences of a Vitruvius environment with dedicated reactions~\cite{hagelUnCertaGatorPropagationUncertainty2026}.
In previous work~\cite{hagelUncertaintyawareDesignDecisions2026}, we have extended uncertainty annotations with stochastic expressions that state how the distribution of a dependent value follows from the distributions of its inputs.
The stochastic expressions could not express a guard on an uncertain value.
ConCón analyzes such a guard in the scenarios T and K (Sect.~\ref{sec:evaluation:setup}).
\citet{makelburgEstimatingInconsistencyResponse2026} represent the admissible states of each model as a constrained zonotope and relate the models through uncertainty mappings, which are affine functions.
ConCón takes the relations between the models from the unmodified \gls{CPR} and evaluator code and reports a verdict per constraint for every region of the uncertainty domain.

\paragraph{Feasible regions in engineering design.}
In set-based concurrent engineering, the engineering functions (e.g., styling and body engineering) communicate sets of feasible designs and look for the intersection of these sets before they commit to one design~\cite{sobekToyotasPrinciplesSetBased1999}.
Solution-space methods sample a black-box simulation to approximate the set of designs that satisfy all requirements by a box~\cite{graffComputationSolutionSpaces2016} or a product of polygons~\cite{harbrechtApproximatingSolutionSpaces2021}.
ConCón executes the code that relates the models and derives the regions from its branch conditions, so a region can have a diagonal boundary that a box covers only in part (Fig.~\ref{fig:cps3}).

\paragraph{Symbolic execution.}
Symbolic execution partitions the input domain of a program into path conditions. Probabilistic symbolic execution weights these path conditions with a uniform input distribution~\cite{geldenhuysProbabilisticSymbolicExecution2012} or with a usage profile~\cite{filieriReliabilityAnalysisSymbolic2013}.
\citet{sankaranarayananStaticAnalysisProbabilistic2013} bound the probability of an assertion over program inputs with known distributions from finitely many paths.
Parameter synthesis partitions most of the parameter space of a Markov model into safe and unsafe regions~\cite{quatmannParameterSynthesisMarkov2016}.
Regions of an input domain with a verdict are thus an established result of these analyses.
\citet{oakesFullContractVerification2018} execute declarative ATL transformations symbolically through a translation to the Turing-incomplete language DSLTrans and prove structural contracts.
For the hybrid language ETL, SEET interprets a model of the transformation symbolically, including its imperative statements, and generates a test model for each satisfiable path condition~\cite{aziziSEETSymbolicExecution2020}.
Both approaches analyze the transformation for every possible source model.
ConCón applies concolic execution to uncertain attributes in an existing model state, whose changes imperative \glspl{CPR} propagate incrementally and whose consistency a separate evaluator checks.
Its regions are correct only under the assumptions A1 to A5.

\section{Conclusion}

Engineers of cyber-physical systems need to know for which realizations of the uncertainties in their models each consistency constraint holds.
In environments that propagate changes between the models automatically, the relations that carry an uncertainty from one model to another already exist as executable \glspl{CPR} and as constraints that an evaluator checks.
In this paper, we presented ConCón, which derives regions of the uncertainty domain with one verdict per constraint from the concolic execution of this unchanged code.
From these regions, engineers can read for which realizations each constraint holds and which attributes carry a symbolic expression over the uncertain attributes.
To obtain correct regions for consistency preservation, ConCón applies each realization as a change together with the incoming change, records the branch decisions of the evaluator, and restricts the recording to the \glspl{CPR} and the evaluator.
Without the first or the second mechanism, the verdicts were wrong for 38\,\% to 55\,\% of the enumerated realizations in our ablations.
In our evaluation, ConCón gave the same verdict per constraint as Mode~1 for every enumerated realization of two brake systems.
For two interacting uncertainties (CPS-3), ConCón reported from two executions the boundary that the constraint defines, whereas a solution box from 1601 sampled evaluations covered 64.8\,\% of the consistent region.
For domains of 41 to 4141 realizations of the first system, ConCón needed 3 to 5 concrete executions. On the largest of these domains, ConCón took 0.8\,s in a warm JVM where Mode~1 took 373\,s.
In the second system, ConCón needed up to 41 executions and took longer than Mode~1.

ConCón does not create elements that are absent in the given state, accepts only attribute changes as incoming changes, and treats a simulator outside the JVM as a black box.
The number of executions grows with the number of paths, which includes branch decisions that do not change a verdict.
Our scenarios do not contain a loop whose number of iterations depends on an uncertain value, so our cost results do not cover this case.

In future work, we plan to derive the affine uncertainty mappings of the zonotope framework~\cite{makelburgEstimatingInconsistencyResponse2026} from the results of ConCón, so that set-based analyses could take their relations from the \glspl{CPR} as well.
We also plan to combine ConCón and Mode~1 in a hybrid mode, which could enumerate the realizations of a region in which ConCón detects a violation of A1 to A5, such as an overflow at its representative.

\section*{Disclosure of AI Use}
We used the coding agent Claude Code (Anthropic) throughout this work, with the models Claude Opus~5.5 and Claude Fable~5.2 (with some subtasks on Claude Haiku models).
The agent implemented the ConCón engine, its tests and the evaluation harness, extended the forks of Galette and Knarr, ran and analysed the experiments, derived the affine rules of the zonotope baseline, drafted the formalization behind Proposition~1 with its proofs in Lean~4 and Isabelle/HOL, searched and summarised related literature, and drafted text of this paper.
The authors defined the conceptual approach, directed the work, decided on the design and the evaluation, and reviewed and revised the text.
We checked the generated implementation through its results.
We compared ConCón's verdicts at every enumerated realization with UncertainTree's Mode~1, whose exploration and execution code comes unchanged from UncertainTree and runs without Galette, Knarr or the solver (RQ1).
The authors examined every deviation that this comparison and the property-based and metamorphic tests reported, and decided how to handle it.
Our replication package describes these checks and their results in detail (\texttt{QUALITY-ASSURANCE.md}).
We additionally used the deep research function of ChatGPT (OpenAI) for literature searches and for an independent review of the draft.
We confirmed every statement about related work in the cited paper as documented in the replication package.

\makeatletter\pre@ack\makeatother

\end{document}